\documentclass[10pt,journal,compsoc]{IEEEtran}
\usepackage[T1]{fontenc}

\usepackage{tabularx}

\usepackage{amsmath}
\usepackage{amssymb}
\usepackage{booktabs}
\usepackage{array}
\usepackage[nocompress]{cite}
\usepackage{hyperref}
\usepackage{xcolor}
\usepackage{graphicx}
\usepackage{ragged2e}
\usepackage{flafter}
\usepackage{placeins}
\usepackage{adjustbox}
\usepackage{dblfloatfix}
\usepackage{float}

\title{H-SCORE: Automated Scoring and Prioritization\\of Hardware and Firmware Vulnerabilities}

\author{Melika~Akbarsharifi,
        Parsa~Mirfasihi,
        Roxana~Akbarsharifi,
        Arthur~Kim,
        Afjal~H.~Sarower,\\
        Soheil~Salehi,
        and~Rozhin~Yasaei%
\IEEEcompsocitemizethanks{%
\IEEEcompsocthanksitem M. Akbarsharifi, P. Mirfasihi, R. Akbarsharifi, A. Kim, and A. H. Sarower are with the
Department of Electrical and Computer Engineering, University of Arizona, Tucson, AZ, USA.
E-mail: akbarsharifi@arizona.edu, parsamirfasihi@arizona.edu, roxanaa@arizona.edu,
akim4@arizona.edu, sarower@arizona.edu.
\IEEEcompsocthanksitem R. Yasaei is with Cyber Operations, Intelligence, and Technology,
University of Arizona, Tucson, AZ, USA. E-mail: yasaei@arizona.edu.
\IEEEcompsocthanksitem S. Salehi is with the School of Electrical, Computing, and Software
Engineering, University of Arizona, Tucson, AZ, USA. E-mail: ssalehi@arizona.edu.}}

\IEEEtitleabstractindextext{%
\begin{abstract}
\justifying Hardware and firmware vulnerabilities present challenges that the Common Vulnerability Scoring System (CVSS) does not adequately capture, including unpatchable silicon defects, shared hardware designs, physical access requirements, and persistent exposure of deployed devices. Existing automated scoring approaches largely reproduce CVSS, inheriting its limitations. This paper presents H-SCORE, a hardware-specific scoring framework that complements CVSS through five dimensions: Physical Access Depth (PAD), Evidence Strength (ES), Hardware Layer (HL), Attack Spread (AS), and Mitigation Status (MS). An automated pipeline of large language model (LLM) agents assigns each level from a fixed evidence snapshot, provides supporting quotations, applies deterministic consistency checks, and updates time-dependent dimensions as new evidence becomes available. Against an expert reference on held-out CVEs, the pipeline achieves 83.2\% exact label agreement, while a locally deployed open-weight model achieves 78.2\%. Evaluated on a corpus of 942 hardware and firmware CVEs with a physical attack vector, H-SCORE differentiates vulnerabilities assigned similar CVSS scores by accounting for hardware-specific properties and remediation status. The framework provides an auditable and dynamically updated assessment of vulnerability properties relevant to remediation prioritization, complementing conventional severity scoring.
\end{abstract}

}

\begin{document}

\maketitle
\IEEEdisplaynontitleabstractindextext
\IEEEpeerreviewmaketitle

\IEEEraisesectionheading{\section{Introduction}\label{sec:introduction}}

\IEEEPARstart{E}{ffective} 
vulnerability management requires not only identifying security weaknesses but also assessing their severity and determining their remediation priority. The Common Vulnerability Scoring System (CVSS), maintained by FIRST, is widely used for this purpose~\cite{first2023cvss40spec}. Its Base metrics quantify a vulnerability's intrinsic severity from exploitability and impact characteristics, and the National Vulnerability Database (NVD) has historically published CVSS base scores for disclosed vulnerabilities~\cite{nvd2026metrics}.

Hardware and firmware vulnerabilities in processors, embedded controllers, and Internet-of-Things (IoT) platforms present distinct challenges. Defects rooted in silicon may not be correctable through field updates, potentially leaving deployed devices exposed throughout their operational lifetime~\cite{lin2025llmhypz}. Shared hardware designs and embedded firmware can introduce the same vulnerability into products from multiple manufacturers. Exploitation may also require varying degrees of physical access, ranging from interaction with external interfaces to invasive chip-level manipulation.

CVSS does not fully capture these characteristics. In CVSS v4.0, the Attack Vector metric assigns a single Physical (AV:P) category without distinguishing external interface access from invasive chip-level exploitation, and no metric describes the root-cause layer or the extent to which a vulnerable design is shared across manufacturers~\cite{first2023cvss40spec}. Exploitation evidence and remediation status are excluded from the base score: CVSS v3.x incorporates them through temporal metrics~\cite{first2019cvss31spec}, whereas CVSS v4.0 retains Exploit Maturity as a threat metric but removes Remediation Level~\cite{first2023cvss40spec}. This matters in practice because NVD provides assessments only for base metrics~\cite{nvd2026metrics}. Fall and Kadobayashi~\cite{fall2019rockstar} further identified discrepancies between the perceived significance of microarchitectural vulnerabilities, such as Spectre~\cite{kocher2019spectre} and Meltdown~\cite{lipp2018meltdown}, and their CVSS scores.

Two further challenges remain. First, existing automated approaches predominantly predict CVSS vectors or scores using machine learning and large language models (LLMs)~\cite{anggita2025bert,bonhomme2025vlai,marchiori2025can,jafarikhah2026description,ozer2026evaluating}, thereby inheriting the limitations of CVSS. LLM-based approaches for hardware and firmware security primarily address vulnerability discovery and detection rather than scoring~\cite{lin2025llmhypz,mane2025automated}, while domain-specific CVSS adaptations have limited applicability across hardware classes~\cite{wang2023automotive,sen2024iiot}. Second, exploitation evidence emerges, vendors release fixes, and products reach their end of life, and static base scores do not capture these developments. The European Union's Cyber Resilience Act reinforces the need for current and traceable assessments by emphasizing exploitation monitoring and remediation throughout a product's support period~\cite{eu2024cra}.

To address these limitations, we present \textbf{H-SCORE}, an automated, evidence-grounded vulnerability scoring framework comprising five complementary dimensions: Physical Access Depth (PAD), Evidence Strength (ES), Hardware Layer (HL), Attack Spread (AS), and Mitigation Status (MS). A multi-agent LLM pipeline assigns rubric-defined levels from public evidence, enforces deterministic consistency checks, and reassesses time-dependent dimensions as evidence evolves. Our contributions are as follows.

\begin{itemize}
    \item \textbf{Hardware-specific scoring framework.} We introduce a formal framework of five complementary dimensions with explicit decision rules that capture hardware-specific and time-dependent characteristics beyond the CVSS base score.

    \item \textbf{Automated and auditable pipeline.} We develop a multi-agent LLM pipeline that assigns levels from public evidence with source-level traceability and deterministic consistency checks, using either hosted or locally deployed open-weight models.

    \item \textbf{Dynamic assessment and evaluation.} We introduce an evidence-driven refresh of exploitation evidence and mitigation status and evaluate H-SCORE on 942 hardware and firmware CVEs through agreement with an independently re-scored expert reference, cross-model comparisons, sensitivity analysis, and comparisons with CVSS and simpler baselines.
\end{itemize}

\section{Related Work}
\label{sec:related-work}

\subsection{Limitations of CVSS in Hardware Security}
\label{subsec:reliability}

The reliability of CVSS has been extensively investigated. Wunder et al.~\cite{wunder2024shedding} surveyed 196 CVSS users and identified inconsistencies in the assessment of Attack Vector, User Interaction, and Scope across common vulnerability types. Among the 59 participants who reassessed the same vulnerabilities nine months later, 68\% assigned different severity ratings. Allodi and Massacci~\cite{allodi2014comparing} demonstrated the limited predictive capability of CVSS scores for real-world exploitation, while Spring et al.~\cite{spring2021time} emphasized the distinction between vulnerability severity and risk. Despite successive CVSS revisions~\cite{balsam2024comprehensive}, physical exploitation remains a single Attack Vector category, while root-cause layers and shared-design exposure remain uncharacterized.

\subsection{Automated Vulnerability Scoring and Discovery}
\label{subsec:llm-cvss}

Machine learning and LLMs have increasingly been employed to automate vulnerability scoring. Anggita and Badieah~\cite{anggita2025bert} developed individual BERT-based classifiers for predicting CVSS base metrics. Bonhomme and Dulaunoy~\cite{bonhomme2025vlai} fine-tuned RoBERTa on more than 600,000 vulnerabilities, achieving over 82\% severity classification accuracy. Marchiori et al.~\cite{marchiori2025can} investigated LLM-based CVSS prediction and found that embedding-based classifiers performed better on the impact metrics. Jafarikhah et al.~\cite{jafarikhah2026description} evaluated general-purpose LLMs across more than 31,000 CVEs, while \"Ozer and D\"undar~\cite{ozer2026evaluating} evaluated nine LLMs on 300 CVEs using code patches, reporting a minimum mean absolute CVSS score error of 1.197. These approaches reduce manual scoring effort, but their reliance on CVSS as the target preserves its hardware-specific limitations.

Ghimire et al.~\cite{ghimire2025hardware} surveyed LLM-assisted hardware design and security. Lin et al.~\cite{lin2025llmhypz} introduced LLM-HyPZ, identifying 1,742 hardware-related CVEs from 2021 to 2024 for the 2025 MITRE CWE Most Important Hardware Weaknesses initiative~\cite{mitre2025mihw}. Feng et al.~\cite{feng2023detecting} surveyed vulnerability detection in IoT firmware, Mane et al.~\cite{mane2025automated} combined EMBA, Ghidra, and LLM reasoning for detection and CWE classification, and Mirfasihi et al.~\cite{mirfasihi2026fedllm4hw} introduced FedLLM4HW for weakness triage in LLM-generated Verilog. These studies address discovery and characterization, not prioritization.

\subsection{Exploitation-Aware Vulnerability Prioritization}
\label{subsec:prioritization}

The Exploit Prediction Scoring System (EPSS) estimates the probability that a vulnerability will be exploited in the wild within a given time window using vulnerability metadata and threat intelligence~\cite{jacobs2021epss}. The Stakeholder-Specific Vulnerability Categorization (SSVC) framework of the Cybersecurity and Infrastructure Security Agency (CISA) considers exploitation status, technical impact, automatability, mission prevalence, and public well-being to derive one of four remediation decisions~\cite{cisa2022ssvc}. Neither explicitly distinguishes physical access depth, root-cause layers, or the breadth of affected hardware designs. H-SCORE incorporates exploitation evidence, including CISA's Known Exploited Vulnerabilities (KEV) catalog, alongside these characteristics and remediation status.

\subsection{Hardware- and Domain-Specific Scoring}
\label{subsec:domain-extensions}

Hepp et al.~\cite{hepp2026cress} introduced CRESS, a framework for quantifying hardware attack scenarios involving reverse engineering, which separates exploitability and impact and derives its weights from interviews with 21 hardware security experts. CRESS focuses on expert-driven assessment of attack scenarios rather than automated, evidence-grounded scoring of disclosed CVEs. Wang et al.~\cite{wang2023automotive} developed CVSSCAV for connected and autonomous vehicles, incorporating real-world exploitation consequences and a Bayesian network classifier, and Sen et al.~\cite{sen2024iiot} adapted CVSS to Industrial Internet-of-Things sensor vulnerabilities in digital wine manufacturing. Their application-specific criteria limit generalization across heterogeneous hardware platforms.

To the best of our knowledge, no existing framework jointly characterizes physical access depth, exploitation evidence, root-cause layers, shared-design exposure, and remediation status through automated, evidence-grounded scoring and reassessment. H-SCORE addresses this gap.


\section{H-SCORE Methodology}
\label{sec:methodology}

H-SCORE characterizes hardware-specific and time-dependent vulnerability properties through five dimensions, each an ordered set of levels governed by explicit, evidence-based classification rules. The dimensions are designed to minimize overlap and avoid duplicating the CVSS impact metrics~\cite{first2023cvss40spec, first2019cvss31spec}. Table~\ref{tab:cvss_mapping} shows what each adds.

\begin{table}[!ht]
\centering
\caption{Each H-SCORE Dimension and Its Closest CVSS Metric}
\label{tab:cvss_mapping}
\footnotesize
\setlength{\tabcolsep}{4pt}
\begin{tabularx}{\columnwidth}{
    @{}
    >{\raggedright\arraybackslash}p{0.075\columnwidth}
    >{\raggedright\arraybackslash}X
    >{\raggedright\arraybackslash}X
    @{}
}
\toprule
\textbf{Dim.} & \textbf{Closest CVSS metric} & \textbf{What H-SCORE adds} \\
\midrule
PAD & One Physical attack vector &
  Three tiers of physical depth \\
\addlinespace[2pt]
ES & Exploit Maturity, temporal in v3.x and threat in v4.0 &
  Evidence specific to the CVE, classified per reference \\
\addlinespace[2pt]
HL & None &
  Root-cause layer \\
\addlinespace[2pt]
AS & None (v4.0 subsequent-system impact is a downstream effect) &
  Design shared across products and manufacturers \\
\addlinespace[2pt]
MS & Remediation Level, temporal in v3.x and dropped in v4.0 &
  Fix coverage in deployed devices and unpatchable roots \\
\bottomrule
\end{tabularx}
\end{table}

\subsection{Physical Access Depth (PAD)}
\label{subsec:pad}

PAD characterizes the minimum depth of physical access required to exploit a vulnerability, independently of exploitation time, equipment cost, and attacker expertise.

\begin{itemize}
    \item \textbf{Transient (T)}: Exploitation requires no access to internal components. This includes attacks through externally accessible ports, connectors, card slots, wireless interfaces, or externally measured emanations, as well as attacks requiring no physical access.
    \item \textbf{Extended (E)}: Exploitation requires opening, partially disassembling, or destroying the device enclosure while leaving the chip packages and circuit board intact. Examples include accessing internal debug interfaces, soldering wires onto existing test pads, clipping onto an in-circuit flash chip, and applying electromagnetic or glitch probes to packaged integrated circuits.
    \item \textbf{Invasive/Specialized (S)}: Exploitation requires breaching or physically modifying the chip package, semiconductor die, or circuit board, such as through chip decapsulation or component removal or replacement.
\end{itemize}

For vulnerabilities with multiple documented exploitation paths, PAD takes the minimum depth required for successful exploitation. Classification requires evidence of where the targeted interface or component is located. The presence of UART, JTAG, or SPI alone is insufficient, as these interfaces may be exposed externally or located within the enclosure.

When no available source establishes the physical access requirements, PAD is assigned Transient, the highest-valued level in Table~\ref{tab:hscore_weights}, and annotated with the \texttt{depth-unknown} tag, so that insufficient documentation does not reduce the remediation priority. Such labels are classified as computed-default. Agreement evaluation excludes computed-default reference labels but retains model predictions for all verified reference labels. Section~\ref{subsec:sensitivity} evaluates the sensitivity of the ranking to this choice.

\subsection{Evidence Strength (ES)}
\label{subsec:es}

ES characterizes the maturity of publicly available exploitation evidence for a specific vulnerability, rather than the likelihood of exploitation. Each reference is assessed individually, and ES takes the highest level that any single reference supports.

\begin{itemize}
    \item \textbf{Theoretical (T):} No source reports the attack carried out against the product or chip named in the CVE. An advisory stating that an attacker could exploit the flaw does not raise the level, and neither does a result obtained on a different product that shares a component.

    \item \textbf{Demonstrated (D):} CVE-specific evidence establishes successful exploitation of the affected product without providing a reusable exploitation mechanism. This includes experimental results, defect reproducers, crash-inducing inputs, and proof-of-concept exploit maturity assessments issued by the product vendor.

    \item \textbf{Weaponized (W):} Publicly available material enables a third party to reproduce the attack without re-deriving its mechanism. This is a released exploit or tool specific to the CVE, or a published step-by-step procedure for a logical attack against the affected product. Side-channel and fault-injection attacks require a released tool, and experimental results alone qualify as Demonstrated.

    \item \textbf{Active (A):} Exploitation against deployed systems is confirmed through inclusion in the KEV catalog~\cite{cisa_kev} or a vendor-issued CVSS v4.0 Exploit Maturity assessment of Attacked supported by CVE-specific reports of actual exploitation.
\end{itemize}

NVD Exploit reference tags, SSVC exploitation assessments, third-party CVSS exploit maturity values, and CAPEC attack likelihood classifications~\cite{mitre_capec} provide context but do not establish an ES level. Vendor-issued exploit maturity values are the one exception, and the Supplement gives their mapping. Inaccessible references cannot support a level and are annotated with the \texttt{source-unread} tag. A Theoretical label therefore indicates insufficient evidence for a higher level, not confirmation that exploitation has never occurred.

\subsection{Hardware Layer (HL)}
\label{subsec:hl}

\begin{figure}[!t]
    \centering
    \includegraphics[width=0.9\columnwidth]             {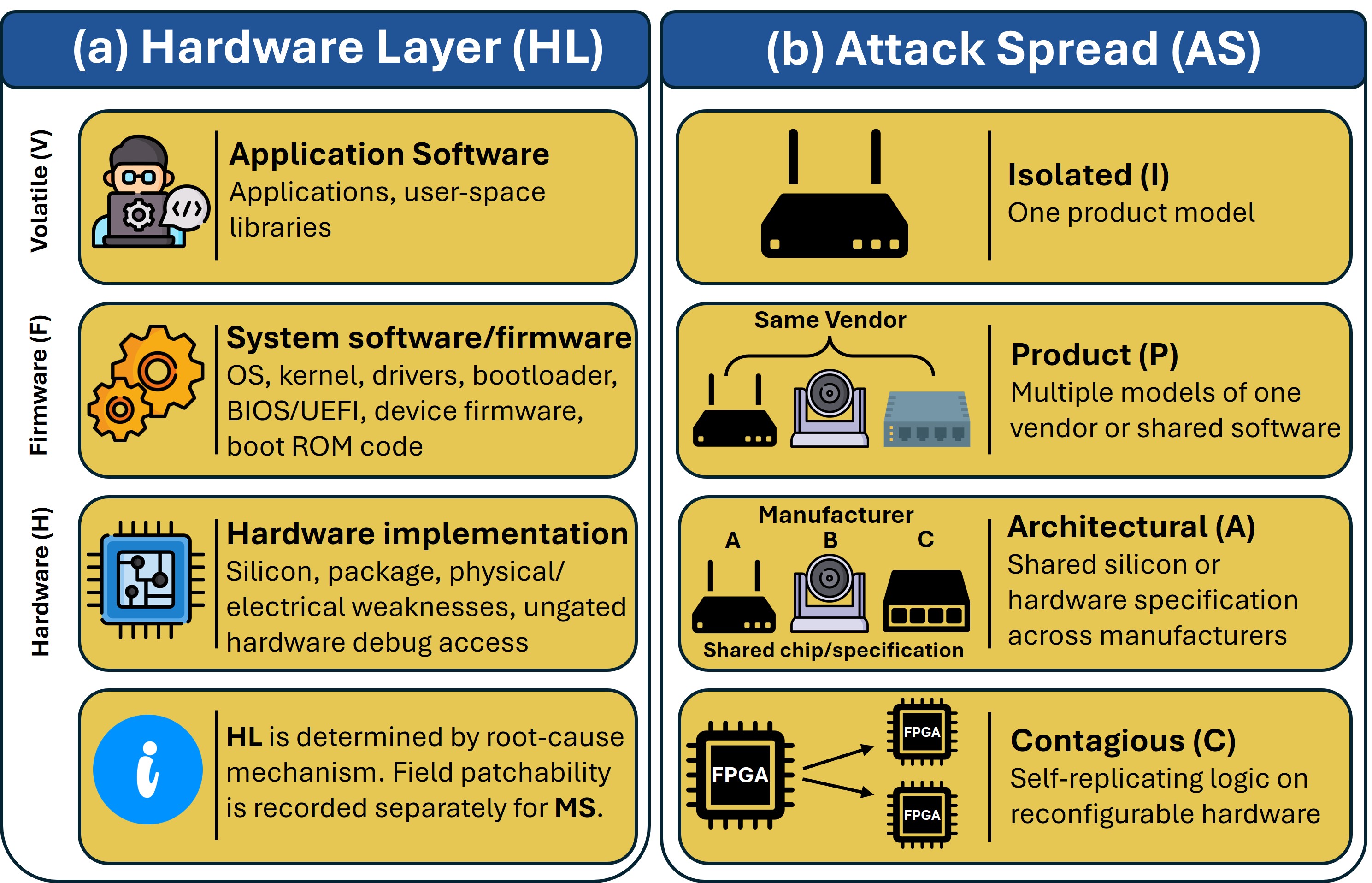}
    \vspace{-1em}
    \caption{Conceptual illustration of the HL and AS dimensions. (a) Classification by architectural root-cause layer. (b) Classification by shared-design exposure across products and manufacturers, with Contagious representing self-replicating logic.}
    \label{fig:hardware_stack}
\vspace{-1em}
\end{figure}

HL characterizes the architectural layer in which the root cause of a vulnerability originates, as illustrated in Fig.~\ref{fig:hardware_stack}(a). It is determined by the underlying vulnerability mechanism rather than the exploitation technique, storage medium, or availability of remediation.

\begin{itemize} 
    \item \textbf{Volatile (V):} The root cause originates in application-level software or user-space libraries. The term denotes the application-level abstraction rather than the physical volatility of the memory storing the code. 
    
    \item \textbf{Firmware (F):} The root cause originates in the logic or configuration of low-level software, including operating systems, kernels, device drivers, bootloaders, BIOS/UEFI, management engines, and device firmware. Defects in boot ROM code are also classified as Firmware, irrespective of whether the memory is reprogrammable. 
    
    \item \textbf{Hardware (H):} The root cause originates in a physical or electrical property of the silicon or its package. Examples include susceptibility to fault injection, power or electromagnetic leakage, absence of a hardware root of trust, and hardware debug access without a software-controlled access restriction.
\end{itemize} 

HL follows the layer responsible for the security failure. For example, a vulnerability resulting from incorrect signature verification is classified according to the layer implementing the verification mechanism. Similarly, a hardware-supported security feature that is incorrectly configured or disabled by firmware is classified as Firmware rather than Hardware. Neither the associated CWE identifier nor the physical location of exploitation is sufficient to establish HL.

Field patchability is recorded separately through the \texttt{root-unpatchable} attribute, which applies to hardware-rooted defects and logic defects permanently embedded in mask ROM. This attribute constrains the applicable MS levels without altering the HL classification (Section~\ref{subsec:ms}). This separation distinguishes the architectural origin of a vulnerability from the availability and coverage of remediation measures. Higher HL values reflect the potential persistence of the underlying defect in deployed devices rather than greater severity, which the CVSS base metrics characterize separately.

\subsection{Attack Spread (AS)}
\label{subsec:as}

AS characterizes the extent to which a vulnerability is shared through common components, hardware designs, or specifications across products and manufacturers, as illustrated in Fig.~\ref{fig:hardware_stack}(b). It measures shared-design exposure rather than the number of affected installations or the probability of attack propagation.

\begin{itemize} 
    \item \textbf{Isolated (I):} The vulnerability is confined to a single product model, irrespective of its affected firmware versions, hardware revisions, or deployed instances. 
    
    \item \textbf{Product (P):} The vulnerability affects multiple product models within one manufacturer's portfolio or originates in a separately distributed software or firmware component, even when that component is adopted by multiple manufacturers. 
    
    \item \textbf{Architectural (A):} The vulnerability originates in shared silicon, including manufacturing-integrated boot ROM code, or a hardware mechanism or specification shared across manufacturers. Classification requires explicit evidence of the common vulnerable component or specification. 
    
    \item \textbf{Contagious (C):} The vulnerability involves self-replicating logic on reconfigurable hardware. This level captures a propagation mechanism beyond shared-design exposure and is retained for completeness, although it is not represented in the evaluated corpus or expert reference set. 
\end{itemize}

If a weakness persists when another vendor's software is used on the same chip, it is classified as Architectural, subject to evidence of cross-manufacturer exposure. For specification-level vulnerabilities, the weakness must originate in the specification itself rather than an individual implementation. Independently introduced weaknesses without a shared vulnerable design are scored per product. When the available sources do not establish whether additional products share the vulnerability, AS is determined from the products identified in the CVE record and annotated with the \texttt{as-unknown} tag. Placing shared hardware above separately distributed software is a hardware-specific prioritization policy rather than a measure of the affected population.

\subsection{Mitigation Status (MS)}
\label{subsec:ms}

MS characterizes the availability and coverage of remediation for deployed devices. It distinguishes correction of the underlying vulnerability from measures that reduce exploitability without eliminating the root cause. Corrections restricted to newly manufactured devices do not constitute remediation.

\begin{itemize} 
    \item \textbf{Fixed (F):} The responsible party has released a fix for every named affected product, either directly or through an upstream component. For vulnerabilities marked \texttt{root-unpatchable}, only recall or replacement reaching deployed devices qualifies as Fixed.
    
    \item \textbf{Partly fixed (P):} A fix is available for a subset of affected products, or its applicability or rollout across affected products remains unconfirmed. 
    
    \item \textbf{Mitigated (M):} No fix reaches deployed devices, but a technical countermeasure reduces exploitability or security impact without eliminating the vulnerability. 
    
    \item \textbf{Unremediated (U):} Deployed devices have neither an applicable fix nor a technical mitigation. This includes cases in which the vendor declined remediation, the product reached its end of life, a documented disclosure went unanswered, a fix was only promised, or only operational advice was provided.
\end{itemize}

Operational recommendations that merely restate exploitation preconditions do not qualify as mitigations. CVSS Remediation Level serves as an evidence pointer rather than a classification rule. Each MS rating carries a scenario-specific tag, such as \texttt{upstream} or \texttt{no-response}, which does not affect the numerical score. When remediation status cannot be established, MS is assigned Unremediated and annotated with the \texttt{unknown} tag. This conservative default prevents undocumented remediation from reducing prioritization while distinguishing missing evidence from confirmed absence of remediation.

\subsection{Composite Scoring Model}
\label{subsec:weight-assignment}

H-SCORE aggregates five complementary vulnerability dimensions into a composite score that characterizes hardware-specific and time-dependent factors relevant to remediation prioritization. Let $\mathcal{D}=\{\mathrm{PAD},\mathrm{ES},\mathrm{HL}, \mathrm{AS},\mathrm{MS}\}$ denote the set of dimensions. Each dimension $d\in\mathcal{D}$ is defined by three or four ordered levels, with each level mapped to a numerical value $s_d\in[0,1]$. Higher values indicate a greater contribution to remediation priority under the proposed scoring policy. The composite score is defined as

\begin{equation}
    \mathrm{H\text{-}SCORE}
    = 10\sum_{d\in\mathcal{D}} w_d s_d,
    \quad
    w_d\geq 0,\quad
    \sum_{d\in\mathcal{D}}w_d=1,
    \label{eq:hscore}
\end{equation}

where $w_d$ denotes the weight assigned to dimension $d$. The formulation uses a nominal scale of 0--10, with a theoretical range of 2--10 under the default configuration.

Table~\ref{tab:hscore_weights} presents the dimension weights and numerical level values. Equal weights ($w_d=0.20$) establish a transparent baseline without imposing an a priori preference among dimensions through differential weighting. Under this configuration, the composite score reduces to twice the sum of the five level values. 

\begin{table}[!ht] 
    \centering 
    \caption{H-SCORE Dimension Weights and Level Values} 
    \label{tab:hscore_weights} 
    \begin{tabular}{lccccc} 
        \toprule 
        \textbf{Dimension} & $\boldsymbol{w_d}$ & \multicolumn{4}{c}{\textbf{Level Values ($s_d$)}} \\ 
        \midrule 
        PAD & 0.20 & S: 0.2 & E: 0.6 & T: 1.0 & -- \\ 
        ES  & 0.20 & T: 0.2 & D: 0.4 & W: 0.7 & A: 1.0 \\ 
        HL  & 0.20 & V: 0.2 & F: 0.6 & H: 1.0 & -- \\ 
        AS  & 0.20 & I: 0.3 & P: 0.6 & A: 0.9 & C: 1.0 \\ 
        MS  & 0.20 & F: 0.1 & P: 0.4 & M: 0.7 & U: 1.0 \\ 
        \bottomrule 
    \end{tabular} 
\end{table}

The level values preserve the ordinal structure of each dimension while reflecting the intended prioritization policy. The three-level dimensions use uniform intervals. For ES, greater increments are assigned to transitions involving reusable exploitation material and confirmed real-world exploitation. For AS, Contagious receives a marginally higher value than Architectural. The Fixed level of MS retains a nonzero value because an available fix may not be deployed. 

The weights and level values are configurable design parameters rather than empirically calibrated measures of remediation urgency. Furthermore, equal weights do not necessarily imply equal influence on the resulting ranking, as each dimension's contribution depends on its numerical range and empirical distribution (Section~\ref{subsec:sensitivity}).

The levels are stored as a dimension vector, so alternative weights require no additional LLM inference.

\subsection{Label Status}
\label{subsec:label-status}

Every scored rating carries one of three label statuses. A rating is verified when a source that was read settles it, unconfirmed when a level is scored but the evidence cannot confirm it (for example, ES \texttt{source-unread} or \texttt{W-vendor-asserted}, or MS \texttt{no-response}), and computed-default when no source settles it and the default is used (PAD \texttt{depth-unknown}, AS \texttt{as-unknown}, MS \texttt{unknown}). All assigned levels, regardless of label status, contribute to the composite score once a CVE's consistency checks are satisfied, and only verified reference labels are included in the evaluation.

\subsection{Scoring Pipeline}
\label{subsec:pipeline}

\begin{figure*}[!t]
\centering
\includegraphics[width=\textwidth]{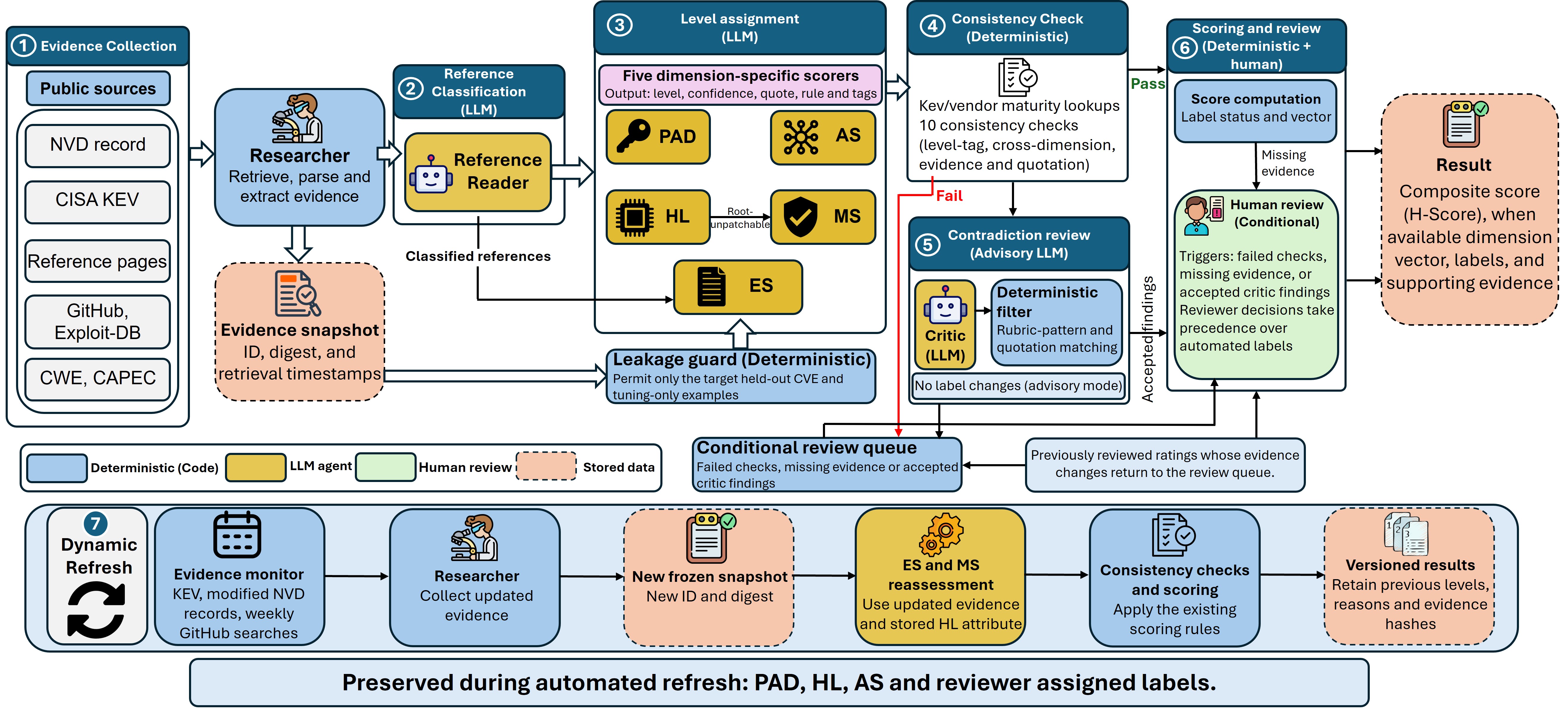}
\vspace{-2em}
\caption{H-SCORE scoring pipeline integrating deterministic evidence collection and consistency checking, dimension-specific LLM agents, advisory contradiction review, conditional human review, and selective reassessment of ES and MS upon changes in exploitation and remediation evidence.}
\label{fig:pipeline}
\end{figure*}

The H-SCORE pipeline integrates LLM-based evidence interpretation with deterministic processing to enforce rubric compliance and preserve evidence provenance. As illustrated in Fig.~\ref{fig:pipeline}, the pipeline comprises seven stages. 

\noindent\textbf{1) Evidence collection (deterministic).} The Researcher preserves the original NVD record~\cite{nvd_api}, including descriptions, CVSS vectors and their sources, CWEs, affected configurations, fixed versions, and reference tags. It records KEV status, retrieves referenced sources, and searches GitHub~\cite{github_api} and Exploit-DB using the CVE identifier. Archived copies are sought for inaccessible references without bypassing access restrictions. Verbatim passages surrounding CVE or product mentions and relevant evidence sections are retained with source positions, retrieval timestamps, and SHA-256 hashes. All subsequent stages use the same frozen evidence snapshot, identified by its ID and content digest.

\noindent\textbf{2) Reference classification (LLM agent).} The Reference Reader classifies references according to the rubric, distinguishing released exploitation material, experimental demonstrations, reproducers, descriptive analyses, and vendor statements to provide structured input for ES. 

\noindent\textbf{3) Level assignment (LLM agents).} Five dimension-specific Scorer agents assign rubric-defined levels. PAD, HL, and AS execute in parallel. ES receives classified references, KEV status, and vendor exploit maturity assessments, while MS receives fixed-version information, advisory passages, and the \texttt{root-unpatchable} attribute from HL. Prompts contain the general rubric, dimension-specific rules and worked examples drawn exclusively from the tuning set, and frozen evidence, formatted identically across CVEs and models. A deterministic leakage guard blocks prompts containing held-out CVE identifiers other than the target. Each agent returns a level, confidence, verbatim quotation, rubric-based justification, and tags.

\noindent\textbf{4) Consistency checks (deterministic).} The checker applies rubric-defined vendor exploit maturity lookups and assigns ES Active to CVEs listed in KEV. Ten deterministic checks enforce level--tag compatibility, cross-dimensional constraints, evidence requirements, and verbatim quotation matching. A CVE that fails any check receives no automated composite score.

\noindent\textbf{5) Contradiction review (LLM agent).} The Critic examines the assigned levels against predefined contradiction patterns. The deterministic checker discards findings that match no admissible pattern or contain quotations absent from the evidence. The Critic runs in one of two modes. In \emph{advisory} mode, accepted findings trigger human review without modifying labels. In \emph{arbitration} mode, the Critic may change a label in a single step, limited to either keeping the original level or adopting the Critic's recommendation. All reported results use advisory mode (Section~\ref{subsec:models}).

\noindent\textbf{6) Scoring and review (deterministic).} The scoring module assigns label statuses (Section~\ref{subsec:label-status}) and computes H-SCORE and its dimension vector for assessments satisfying the consistency checks. Failed checks, missing descriptions, absence of readable references, and accepted Critic findings trigger human review. Reviewer-assigned labels take precedence and cannot be overwritten by subsequent automated runs.

\noindent\textbf{7) Dynamic refresh.} A deterministic monitor checks KEV, modified NVD records, and weekly GitHub searches for new proof-of-concept repositories. New evidence triggers a new frozen snapshot. ES and MS are reassessed using the updated evidence and stored \texttt{root-unpatchable} attribute, followed by consistency checking and score recomputation. PAD, HL, AS, and reviewer-assigned labels remain unchanged. Reviewed ratings with updated evidence return to the review queue. Changes are logged with previous and updated levels, justifications, and evidence hashes. Historical snapshots are retained for auditing. Section~\ref{subsec:refresh} demonstrates the refresh mechanism.

\section{Experimental Setup}
\label{sec:experiments}

\subsection{Corpus}
\label{subsec:corpus-def}

The corpus was built from the 1{,}739 CVEs that NVD listed on April 12, 2026, with the CVSS v3.x Attack Vector Physical, a well-defined and reproducible selection. Fixed rules kept a CVE as a hardware or firmware vulnerability when its weakness class (CWE) is typical of such flaws, such as a debug-interface, firmware-signing, or memory-safety weakness, or when its description names a hardware or firmware element, such as USB, JTAG, BIOS, or firmware. This kept 943 CVEs and set aside 312 software CVEs and 484 that the rules could not classify. NVD has since rejected one of the 943, leaving 942. The CVEs range from 2007 to 2026 by identifier, with 79\% from 2017 to 2023. Every CVE has a CVSS v3.x base score, v3.1 for 758 and v3.0 for 184, and comparisons with CVSS use this score. All evidence was collected into a single snapshot on November 11 and 12, 2026, and every model scored the corpus from that snapshot.

\subsection{Expert Reference Set}
\label{subsec:reference}

The reference was built by a hardware security researcher among the authors, who scored 106 CVEs from the corpus on all five dimensions using rubric version 2.0, which was frozen before any evaluation run. For each of the 530 labels, the reference records the level, the rubric rule applied, the supporting evidence and its source, and the label status (Section~\ref{subsec:label-status}). The CVEs were chosen to cover a range of vulnerability types, so that every level of every dimension appears except Contagious.

The 106 CVEs were split before any model was run. The 21 \emph{tuning} CVEs supply the calibration examples in the rubric and the worked examples in the Scorer prompts. The other 85 are \emph{held out}. They are never named in the rubric or used as examples in any prompt, which the leak guard enforces, and they are used only for evaluation. Of the 425 held-out labels, 380 are verified by a cited source. Agreement is evaluated on the 380 verified reference labels, for which the assigned levels are supported by documented evidence.

To test whether the reference reflects the rubric rather than one rater's personal judgment, a second author scored all 106 CVEs again, using only the rubric and the collected evidence and without seeing the first annotator's labels. The second annotator first calibrated on the 21 tuning CVEs and then labeled the 85 held-out CVEs. The two annotators agreed exactly on 78.2\% of the 380 verified held-out labels (Section~\ref{subsec:validation}).

\subsection{Models and Runs}
\label{subsec:models}

The corpus was scored with four LLMs. The two hosted models, GPT-5.6 Luna and Claude Haiku 4.5, were reached through the OpenAI-compatible CyVerse AI2S gateway. Haiku ran at temperature 0, and Luna at its default temperature, the only setting it accepts. The two open-weight models, Qwen2.5-14B-Instruct and Llama~3.1~8B, ran offline on a single 24~GB GPU (NVIDIA RTX 4090) under Ollama 0.40.16 with 4-bit quantization (Q4\_K\_M) at temperature 0. All four used the same snapshot, rubric, worked examples, and scoring code, and ran between November 12 and 14, 2026.

All reported results use the Critic in advisory mode. Luna and Haiku ran in this mode directly. Qwen and Llama ran in arbitration mode, and we rebuilt their advisory-mode results by replaying the logged responses of those runs, without new model calls. As a check, replaying the same logs in arbitration mode reproduced every stored record exactly. We do not use arbitration mode for the results because it lowered agreement with the reference on the tuning set. A later comparison with Qwen on the 85 held-out CVEs confirmed this, at 78.2\% in advisory mode against 76.6\% in arbitration mode (Supplement, Section~S1).

At public list prices, scoring the corpus cost US\$21 with Luna and US\$42 with Haiku, about 2 and 4.5 cents per CVE. The open-weight models needed only local compute, 11.3~h for Qwen and 7.0~h for Llama, including the arbitration calls. Luna is the primary model. Haiku and Qwen serve as robustness checks, and Llama, whose labels most often fail the consistency checks (only 341 of the 942 scored CVEs receive an H-SCORE), is used only for validation.

\subsection{Metrics and Statistical Tests}
\label{subsec:metrics}

Agreement with the reference is reported as exact agreement and as agreement within one adjacent level, which is less strict on PAD and HL because they have only three levels. For the composite score, we report the mean absolute difference from the reference H-SCORE and Spearman's $\rho$. Agreement between two models on the whole corpus adds Cohen's quadratic-weighted $\kappa$~\cite{cohen1968weighted}, which discounts the agreement expected by chance when most CVEs share one level.

For comparisons with CVSS, each CVE receives a percentile rank under each score, with tied CVEs sharing their average rank, and the difference between the two ranks shows how far H-SCORE moves the CVE. Differences in the CVSS score between groups of CVEs use the two-sided Mann--Whitney $U$ test~\cite{mann1947test}, with the rank-biserial correlation $r$ as effect size. Trends use the Jonckheere--Terpstra test~\cite{jonckheere1954distribution}, and shares are compared with Fisher's exact test. The comparisons use all CVEs with an H-SCORE and are repeated in two checks on the default levels: once without the CVEs whose PAD is a default, and once with every label that is not verified set first to the lowest and then to the highest level of its dimension.

Sensitivity to the weights uses 10{,}000 weight vectors drawn from a flat Dirichlet distribution, which makes every weighting equally likely. The top 10\% of a ranking is every CVE whose score is at or above that of the CVE at rank $\lceil 0.1n \rceil$, so ties can make the group larger than 10\%. Two such groups are compared by the Jaccard index and, where noted, by the overlap coefficient, the number of CVEs in both groups divided by the size of the smaller group.

\section{Results}
\label{sec:results}

\subsection{Agreement With the Expert Reference}
\label{subsec:validation}

Table~\ref{tab:validation} compares each model with the expert reference on the 380 verified labels of the 85 held-out CVEs. GPT-5.6 Luna agreed with the reference on 83.2\% of labels exactly and on 96.3\% within one adjacent level. Claude Haiku 4.5 reached 79.2\%, and Qwen2.5-14B reached 78.2\% while running locally on a single GPU, so a 14-billion-parameter open-weight model came within about five percentage points of the best hosted model. Llama~3.1~8B was clearly weaker, at 65.8\%. It also often quoted its sources inaccurately, so most of its labels failed the consistency checks, and it received an H-SCORE for only 36 of the 85 held-out CVEs.

\begin{table}[!htp]
\caption{Agreement With the Expert Reference on the 85 Held-Out CVEs}
\label{tab:validation}
\centering
\footnotesize
\setlength{\tabcolsep}{2.8pt}
\begin{tabular}{@{}lcccccc@{}}
\toprule
 & & & \multicolumn{2}{c}{\textbf{Hosted}} & \multicolumn{2}{c}{\textbf{Local}} \\
\cmidrule(lr){4-5}\cmidrule(lr){6-7}
 & \textbf{Labels} & \textbf{Baseline} & \textbf{Luna} & \textbf{Haiku} & \textbf{Qwen} & \textbf{Llama} \\
\midrule
PAD & 62 & 71.0 & 80.6 & 82.3 & 85.5 & 72.6 \\
ES  & 84 & 71.4 & 85.7 & 85.7 & 78.6 & 72.6 \\
HL  & 85 & 69.4 & 92.9 & 81.2 & 77.6 & 71.8 \\
AS  & 85 & 69.4 & 85.9 & 69.4 & 74.1 & 63.5 \\
MS  & 64 & 75.0 & 65.6 & 78.1 & 76.6 & 45.3 \\
\midrule
All, exact      & 380 & 71.1 & \textbf{83.2} & 79.2 & 78.2 & 65.8 \\
All, within one & 380 & --- & \textbf{96.3} & 95.8 & 95.3 & 92.4 \\
\midrule
CVEs with H-SCORE & & & 82   & 72   & 63   & 36   \\
Mean abs.\ diff.  & & & 0.59 & 0.59 & 0.65 & 0.93 \\
Spearman $\rho$   & & & 0.69 & 0.62 & 0.67 & 0.39 \\
\bottomrule
\end{tabular}

\vspace{3pt}
\parbox{\columnwidth}{\footnotesize Exact agreement in percent on verified reference labels. Labels gives their number per dimension. Baseline always predicts the most common reference level (Transient, Theoretical, Firmware, Product, and Fixed). The last three rows compare each model's H-SCORE with the reference H-SCORE on the held-out CVEs whose labels all pass the consistency checks.}
\vspace{-2em}
\end{table}

When the three stronger models disagreed with the reference, they almost always chose an adjacent level. Exact agreement was lowest on MS for Luna (65.6\%) and on AS for Haiku (69.4\%) and Qwen (74.1\%). Because most CVEs share the same levels, a baseline that ignores the evidence and always predicts the most common reference level is already correct on 71.1\% of labels. The three models beat it overall by 7 to 12 points. The exception is MS, where predicting Fixed for every CVE is correct 75.0\% of the time, which Luna does not reach and Haiku and Qwen only just exceed. MS is therefore the weakest dimension for labeling. Of Luna's 22 MS errors, 14 are CVEs that the reference marks Fixed but that Luna labels Partly fixed, Mitigated, or Unremediated.

The reproducibility of the reference gives a natural point of comparison. On the same 380 labels, the second annotator (Section~\ref{subsec:reference}) agreed with the reference exactly on 78.2\%, with quadratic-weighted $\kappa$ from 0.50 on ES and 0.56 on AS to 0.78 on HL. The three stronger models therefore match the reference about as closely as a second human expert does.

On the composite score, the H-SCOREs of Luna, Haiku, and Qwen differ from the reference H-SCORE by 0.59--0.65 points on average and rank the held-out CVEs in a similar order (Spearman's $\rho = 0.62$--$0.69$). All three score slightly higher than the reference on average, by 0.14 to 0.32 points. On the 55 held-out CVEs that all three models score, Luna again agrees best, with $\rho = 0.73$ and a mean absolute difference of 0.48, followed by Haiku and Qwen, with $\rho$ of 0.64 and 0.65 and differences of 0.56 and 0.60.

To understand the remaining errors, we checked each of Luna's 64 disagreements against the full sources. Thirty-one of them (48\%) are model errors. Half of the PAD errors, for example, involve fault-injection or electromagnetic attacks, which the rubric places at Extended because the probe must reach the chip, but to which Luna gave the \texttt{depth-unknown} default. Another 14 (22\%) arise where the rubric does not settle the case, mostly on MS, when an upstream fix exists but the downstream products named in the CVE are not each shown to be fixed. Fourteen more (22\%) come from the evidence. In nine of them, the decisive source was unreadable when the snapshot was taken or lies outside the CVE's references, and in the other five, the decisive sentence did not reach any extracted passage. The remaining five (8\%) trace to the reference itself.

The second annotator's labels support the reference. The two annotators jointly reviewed all 57 disagreements where both had assigned a source-confirmed label (81.8\% agreement on those 314 labels). The reference was upheld in 55 cases and found wrong in two. One of the two is among the five errors above, and the other is new, so the two checks together identified six reference errors (1.6\% of the 380 labels). All reported figures use the original labels. Correcting the six, which leaves 378 verified labels, gives exact agreement of 84.1\% for Luna, 78.8\% for Haiku, and 78.0\% for Qwen.

The three models also agree with one another across the whole corpus. For any two of Luna, Haiku, and Qwen, 82--84\% of labels match exactly and 97--98\% fall within one adjacent level. Quadratic-weighted $\kappa$ is highest on MS, at 0.80--0.85, and lowest on PAD, at 0.32--0.51, because nearly every CVE is Transient and Haiku places 21\% of CVEs at Extended, against 4--5\% for Luna and Qwen. The H-SCOREs of each pair correlate at $\rho = 0.66$--$0.75$. The models agree least on which CVEs belong in the top 10\%. Of the CVEs in the smaller of two top-10\% groups, only 58--77\% also appear in the other model's top 10\%. Section~S5 of the Supplement gives further detail on these comparisons.

\subsection{What H-SCORE Reveals About the Corpus}
\label{subsec:corpus}

\begin{figure}[!htp]
\centering
\includegraphics[width=0.80\columnwidth]{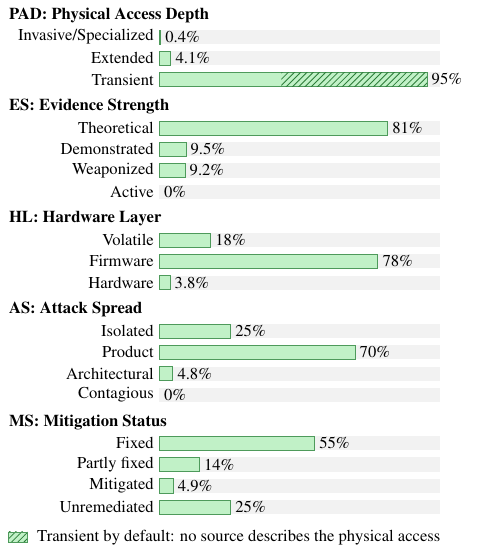}
\vspace{-1em}
\caption{Share of the 896 CVEs with an H-SCORE at each level of the five dimensions, from the labels of GPT-5.6 Luna. Within each dimension, levels run from lower to higher value. The hatched part of PAD Transient marks CVEs that take this level by default because no source describes the physical access.}
\label{fig:dims}
\end{figure}

Fig.~\ref{fig:dims} shows how the corpus is distributed over the levels of each dimension. Five findings stand out, and unless stated otherwise, each holds for the labels of Claude Haiku 4.5 and Qwen2.5-14B as well as for those of Luna. Percentages are shares of the CVEs that receive an H-SCORE, which are 896 for Luna, 755 for Haiku, and 706 for Qwen. The Supplement (Section~S2) gives the shares for each model.

First, the public record rarely says how deep an attacker must reach. Every CVE in the corpus has the CVSS Attack Vector Physical, yet for 52\% of them, no source describes the physical action, so PAD takes its default of Transient. Only 41 CVEs (4.6\%) are placed at a deeper level, so PAD separates few CVEs in practice.

Second, a small group of flaws cannot be removed from deployed devices. Most CVEs have their root cause in firmware (78\%) or in application software (18\%), where an update can fix them. The remaining 34 (3.8\%) lie in the hardware itself. Luna marks none of these 34 as Fixed. It labels 24 Unremediated and 10 Mitigated. For 20 of these 24, Unremediated is the default because no source establishes whether a fix exists. Haiku and Qwen place more CVEs at this level (46 and 58) and mark some of them Fixed (13\% and 31\%), which the rubric allows only when the vendor recalls or replaces the affected part. Half of Luna's 34 (17) are also Architectural, so the same flaw is present in the products of several manufacturers.

Third, most CVEs have no public evidence of exploitation specific to them. ES is Theoretical for 81\% of these CVEs, while 85 (9.5\%) are Demonstrated and 82 (9.2\%) are Weaponized. One corpus CVE, CVE-2025-24200, is listed in KEV, and every model labels it Active. It has no H-SCORE under Luna because one quotation failed a consistency check, so it is not among the 896 CVEs in Fig.~\ref{fig:dims}.

Fourth, deployed devices often remain exposed. A fix covers all named products for 55\% of CVEs, 14\% are only partly fixed, and 30\% are Mitigated or Unremediated. For 170 of Luna's 228 Unremediated CVEs, however, this level is a default because no source establishes whether a fix exists. The same holds for 109 of 199 under Haiku but only 24 of 196 under Qwen, which attributes 123 to a vendor that did not respond. Combining the third and fourth findings, 30 CVEs (3.3\%) have public exploitation material and no documented remedy for deployed devices (ES Weaponized or Active with MS Unremediated). A source confirms the missing remedy for 4 of them, the vendor did not respond for 7, and the status of the other 19 is unknown. Their mean H-SCORE is 7.4, against 5.4 for the rest.

Fifth, across all three models, no pair of dimensions exhibits an absolute Spearman correlation exceeding 0.32, indicating limited pairwise association within the evaluated corpus. This observation is consistent with the design objective of minimizing overlap among dimensions (Section~\ref{sec:methodology}).

\subsection{H-SCORE Compared With CVSS}
\label{subsec:vs-cvss}

\begin{figure}[!t]
\centering
\includegraphics[width=0.85\columnwidth]{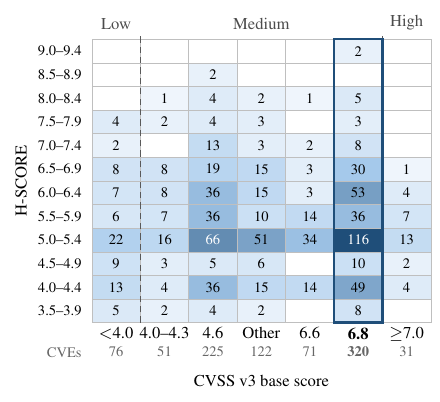}
\vspace{-1.5em}
\caption{CVSS v3 base score against H-SCORE for the 896 CVEs scored by GPT-5.6 Luna. Each cell gives the number of CVEs, and the number below each column gives its total. Other holds the remaining Medium scores from 4.7 to 6.9. The outlined column holds the 320 CVEs tied at CVSS 6.8.}
\label{fig:heatmap}
\vspace{-1em}
\end{figure}

Fig.~\ref{fig:heatmap} places each CVE by its CVSS v3 base score and its H-SCORE. CVSS concentrates the corpus on a few values. Of the 896 scored CVEs, 789, or 88\%, fall in the Medium band, and the three scores 6.8, 4.6, and 6.6 alone account for 69\% of all CVEs. H-SCORE spreads each of these columns over most of its range. The 320 CVEs tied at CVSS 6.8, for example, take 22 distinct H-SCOREs between 3.6 and 9.2. The two scores are uncorrelated. Spearman's $\rho$ between them is $-0.035$ for Luna, with $p = 0.29$, and $-0.021$ and $-0.051$ for Haiku and Qwen. H-SCORE therefore orders CVEs by properties that CVSS does not reflect.

\textit{Reordering.} For 491 CVEs, or 55\% of those with an H-SCORE, the percentile ranks under the two scores differ by more than 25 points. H-SCORE raises 252 of them and lowers 239, and Haiku and Qwen move similar shares, 54\% and 53\%. Table~\ref{tab:reorder} shows which properties these CVEs carry. The raised CVEs carry the properties that CVSS leaves out of its base score at about twice their overall rate or more, while the lowered CVEs almost never carry any of them. PAD plays no part in either direction because nearly every CVE is Transient. The number of CVEs that move is what chance would produce: a permutation that breaks the link between the two scores moves 54\% to 55\% on average, with a 95\% interval of 51\% to 58\%. The relevance of the reordering lies in the properties of the CVEs that move.

\begin{table}[!htp]
\caption{ CVE Property Prevalence for H-SCORE Percentile Rank Changes Beyond ±25 Points and All CVEs (GPT-5.6 Luna)}
\label{tab:reorder}
\centering
\begin{tabular}{@{}lccc@{}}
\toprule
Property & Raised & Lowered & All CVEs \\
 & ($n=252$) & ($n=239$) & ($n=896$) \\
\midrule
HL Hardware              & 9.9\%  & 0.0\% & 3.8\%  \\
AS Architectural         & 10.7\% & 0.4\% & 4.8\%  \\
ES Weaponized or Active  & 18.3\% & 1.7\% & 9.2\%  \\
MS Mitigated or Unremediated & 59.1\% & 1.3\% & 30.4\% \\
PAD Transient            & 96.4\% & 94.1\% & 95.4\% \\
\bottomrule
\end{tabular}
\end{table}

Two CVEs outside the reference set illustrate the two directions. CVE-2025-11644 has a CVSS score of 4.2, in the lowest tenth of the corpus, and an H-SCORE of 7.8 with the vector T/W/F/P/U, in the top 3\%. The flaw exposes stored secrets through a debug interface of a line of pet cameras. Exploit material for it has been publicly released, and no source shows a fix, both of which lie outside the CVSS base score. CVE-2020-10125 shows the opposite direction. It has a CVSS score of 7.6, the highest that a physical attack vector allows under CVSS v3.x, and an H-SCORE of 4.2 with the vector E/T/F/P/F. The flaw, weak keys in the update validation of an ATM software platform, can be reached only by opening the ATM. No readable source reports a demonstration, although one reference could not be retrieved, and the vendor has fixed every named version. CVSS scores it high because its impact is high and extends beyond the vulnerable component.

\textit{Hardware-rooted flaws under CVSS.} The 34 CVEs at HL Hardware receive lower CVSS scores than the rest. Their median score is 4.6, against 6.4 for the other CVEs, with a Mann--Whitney $p$ of 0.004 and a rank-biserial $r$ of $-0.28$. Haiku and Qwen show the same direction, with $p = 0.006$ and $p = 0.009$. The likely reason is that in a corpus where every attack is physical, the exploitability metrics vary little, so the impact pattern sets the score almost alone, and hardware-rooted flaws are more often recorded with a single impact, 65\% of them against 37\% of the rest (Fisher's exact $p = 0.002$). This result needs care, however, because it rests mainly on the 174 CVEs scored with CVSS v3.0, all published between 2016 and 2019. The 722 CVEs scored with v3.1 show the same medians, but there the difference is not significant for any model, with $p$ between 0.12 and 0.17 (Supplement, Section~S5).

\textit{Accumulated properties.} The CVSS score also does not rise with the number $k$ of aggravating properties that a CVE carries, counting HL Hardware, AS Architectural, ES Weaponized or Active, and MS Mitigated or Unremediated. The median CVSS score falls from 6.4 at $k = 0$ to 4.6 at $k \ge 3$, a weak trend with a Jonckheere--Terpstra $p$ of 0.037 for Luna, 0.045 for Haiku, and 0.062 for Qwen. H-SCORE, in contrast, rises with $k$ as designed, with $\rho = 0.80$.

\subsection{Sensitivity of the Ranking}
\label{subsec:sensitivity}

H-SCORE depends on two sets of design choices: the weights and the level values. Table~\ref{tab:sensitivity} reports the Spearman correlation between each alternative ranking and the ranking at the current settings.

\begin{table}[!htb]
\caption{Spearman Correlation Between the Ranking Under Each Alternative and the Ranking at the Current Weights and Level Values}
\label{tab:sensitivity}
\centering
\footnotesize
\setlength{\tabcolsep}{5pt}
\begin{tabular}{@{}lccc@{}}
\toprule
Alternative & Luna & Haiku & Qwen \\
\midrule
\multicolumn{4}{@{}l}{\textit{Random weights (10,000 vectors)}} \\
\quad Median            & 0.908 & 0.904 & 0.908 \\
\quad 5th percentile    & 0.581 & 0.505 & 0.503 \\
\multicolumn{4}{@{}l}{\textit{One dimension left out (others at 0.25)}} \\
\quad PAD & 0.985 & 0.934 & 0.976 \\
\quad ES  & 0.946 & 0.948 & 0.971 \\
\quad HL  & 0.920 & 0.949 & 0.908 \\
\quad AS  & 0.950 & 0.925 & 0.918 \\
\quad MS  & 0.528 & 0.567 & 0.417 \\
\multicolumn{4}{@{}l}{\textit{Level values (equal weights)}} \\
\quad Evenly spaced     & 0.998 & 0.998 & 0.997 \\
\quad MS Partly fixed 0.25 & 0.993 & 0.998 & 1.000 \\
\quad MS Partly fixed 0.55 & 0.986 & 0.994 & 0.995 \\
\bottomrule
\end{tabular}
\end{table}

\textit{Level values.} The ranking hardly depends on the level values. Replacing them with evenly spaced values, or moving MS Partly fixed to 0.25 or 0.55, keeps the correlation with the original ranking at 0.986 or higher in all three models. The top 10\% of CVEs changes only in size. The smaller of the original and the new group always lies wholly inside the larger, and their Jaccard overlap ranges from 80\% to 100\%.

\textit{Weights.} The ranking depends more on the weights. Across weight vectors drawn uniformly from all possible weightings, including extreme ones that give a single dimension most of the weight, the median correlation is 0.90--0.91 in all three models, but the 5th percentile falls to between 0.50 and 0.58. Most of this effect comes from one dimension. Leaving out any dimension other than MS keeps the correlation at 0.908 or higher, while leaving out MS lowers it to between 0.42 and 0.57. The reason is that MS carries most of the variance of H-SCORE, 63\% for Luna, 60\% for Haiku, and 72\% for Qwen, while PAD carries at most 4\%. A user who gives MS a low weight should therefore expect a different ranking. The top 10\% is less stable than the ranking as a whole. Under random weights, the median Jaccard overlap between the new and the original top 10\% is 76\% for Luna, 74\% for Qwen, and 45\% for Haiku.

\textit{Default levels.} Leaving out the CVEs whose PAD is a default does not change the comparison with CVSS. H-SCORE remains at most weakly correlated with CVSS, with $\rho = -0.10$, and the gap between hardware-rooted CVEs and the rest grows to $r = -0.39$, with $p = 0.002$. A second test sets every label that is not verified to the lowest or to the highest level of its dimension. H-SCORE again stays uncorrelated with CVSS in all three models, with $\rho$ between $-0.07$ and $0.01$. The ranking itself, however, does depend on these labels. With every such label at its highest level, its correlation with the original ranking is between 0.77 and 0.92. At the lowest level, it falls to about 0.40, mainly because the many CVEs with a default PAD drop to the lowest PAD level. Of the CVEs in Luna's original top 10\%, only 47\% remain in the first case and 26\% in the second. Where a level is not verified, the value assumed for it therefore shapes which CVEs rank highest, though not how H-SCORE relates to CVSS.

\subsection{Comparison With Simpler Baselines}
\label{subsec:baselines}

Table~\ref{tab:baselines} compares the full H-SCORE ranking with four simpler baselines built from MS, ES, and CVSS. Agreement is reported as the Spearman correlation between the two rankings and as the Jaccard overlap of their top 10\% groups.

\begin{table}[!ht]
\caption{Agreement of Simpler Baselines With the H-SCORE Ranking}
\label{tab:baselines}
\centering
\footnotesize
\setlength{\tabcolsep}{3pt}
\begin{tabular}{@{}lcccccc@{}}
\toprule
 & \multicolumn{3}{c}{\textbf{Spearman} $\boldsymbol{\rho}$} & \multicolumn{3}{c}{\textbf{Top 10\% overlap}} \\
\cmidrule(lr){2-4}\cmidrule(l){5-7}
\textbf{Baseline} & Luna & Haiku & Qwen & Luna & Haiku & Qwen \\
\midrule
MS             & 0.81 & 0.72 & 0.80 & 45\% & 34\% & 48\% \\
MS + ES        & 0.85 & 0.78 & 0.81 & 46\% & 34\% & 48\% \\
CVSS           & $-0.04$ & $-0.02$ & $-0.05$ & 9\% & 8\% & 11\% \\
CVSS + MS + ES & 0.57 & 0.55 & 0.56 & 25\% & 28\% & 26\% \\
\bottomrule
\end{tabular}

\vspace{3pt}
\parbox{\columnwidth}{\footnotesize Top 10\% overlap is the Jaccard index, with ties included. MS + ES is the sum of the two level values, and CVSS + MS + ES is the sum of the standardized CVSS score and the standardized MS + ES value.}
\end{table}

\textit{Mitigation Status.} MS has the largest influence on the ranking. Although all dimensions have equal weight, MS alone correlates with the full H-SCORE at 0.72 to 0.81 because its levels vary most across the corpus. MS alone does not isolate the top CVEs, however. It has only four levels, so all Unremediated CVEs, about a quarter of the corpus, tie at the highest rank. This group includes 89\% to 92\% of the H-SCORE top 10\%, but at least half of its members fall outside that top 10\%.

\textit{Remaining dimensions.} The other dimensions order the CVEs that MS leaves tied. Under Luna, the 228 Unremediated CVEs receive H-SCOREs from 5.2 to 9.2, and 108 of them are in the top 10\%. These 108 have stronger evidence of exploitation, a root deeper in the hardware, and a wider spread than the other 120. HL and AS contribute most to this separation, followed by ES (Supplement, Section~S5).

\textit{CVSS.} CVSS is uncorrelated with H-SCORE, and the overlap of their top 10\% groups is no larger than expected by chance. Combining CVSS with MS and ES gives lower agreement than MS alone.

These results characterize H-SCORE as a remediation-anchored multidimensional assessment. MS has the largest influence on the ranking within the evaluated corpus, while the remaining dimensions provide finer discrimination among vulnerabilities with equivalent mitigation status. Their relative influence depends on the vulnerability population and the availability of supporting evidence.

\subsection{Refresh Demonstration}
\label{subsec:refresh}

The refresh step of Section~\ref{subsec:pipeline} was run on a copy of the Luna results on November 16, 2026, four days after collection of the pinned snapshot ended. In 32 minutes, it checked KEV, 5,023 modified NVD records, and GitHub for the 854 CVEs below ES Weaponized. It found one new repository, which it classified as descriptive, so no level changed. We then ran three simulated cases. A new KEV listing raised ES to Active, which moved the composite from 5.0 to 6.6; a new fixed version lowered MS to Fixed; and a level set by a reviewer was sent back for review instead of being overwritten. PAD, HL, and AS never changed; each change was logged with its triggering evidence; and the refresh produced a new sealed snapshot, so earlier scores remain reconstructable. These cases verify the mechanism but do not indicate how often such changes occur. The full log is in Section~S3 of the Supplement.
\section{Discussion}
\label{sec:discussion}

\subsection{Using H-SCORE Alongside CVSS}
\label{subsec:with-cvss}

CVSS and H-SCORE answer different questions and are meant to be read together. The CVSS base score combines the exploitability of a flaw with the direct impact of a successful attack, while H-SCORE records the hardware-specific and time-dependent properties that this score leaves out. A simple way to combine them is to order CVEs by CVSS band and, within each band, by H-SCORE, which separates the many CVEs that CVSS places in the same band (Section~\ref{subsec:vs-cvss}).

The individual levels also point to actions that a single score cannot. A hardware root that is only mitigated or left unremediated stays on deployed devices, so the response is a compensating control, such as restricting physical access or disabling a debug interface, or a plan to replace the part. A flaw shared across manufacturers (AS Architectural) should be checked across the product portfolio and raised with suppliers. A Partly fixed status calls for asking the vendor which products the fix covers. Because the refresh step updates ES and MS, a CVE whose evidence rises to Weaponized or Active can be re-triaged without waiting for its CVSS record to change.

\subsection{Limitations and Future Directions}
\label{subsec:limitations}

Both annotators of the reference are authors, so an external annotator panel would strengthen it. Whether the H-SCORE ordering improves remediation decisions requires practitioner or outcome data, such as later exploitation, and is the main direction for future work.

Conservative default assignments prevent incomplete documentation from artificially lowering remediation priority. However, these assignments can substantially influence the highest-ranked vulnerabilities, as shown in Section~5.4. Consistency-check acceptance also varies across models, potentially introducing selection effects into corpus-level comparisons. Composite scores and rankings should therefore be interpreted alongside their dimension vectors, label statuses, and scoring coverage.

The consistency checks establish quotation traceability and enforce rubric-defined evidence requirements but do not independently establish source correctness or semantic entailment. Inaccurate, outdated, or adversarially constructed sources may therefore influence LLM-based classifications. ES Active relies on public evidence of exploitation, favoring auditability over coverage of private threat intelligence, and the refresh step reassesses ES and MS, the dimensions most likely to change after disclosure. Finally, the corpus is selected by physical attack vector, and extending it to hardware flaws exploitable without physical access, such as microarchitectural attacks, is a natural next step.
\section{Conclusion}
\label{sec:conclusion}

H-SCORE complements CVSS through five hardware-specific and time-dependent dimensions assigned from public evidence by an automated, auditable scoring pipeline. On 85 held-out CVEs, GPT-5.6 Luna achieved 83.2\% exact label agreement, while a locally deployed 14-billion-parameter model achieved 78.2\%. Evaluation on a corpus of 942 CVEs demonstrates that H-SCORE distinguishes vulnerabilities with similar CVSS scores by incorporating hardware-specific properties and remediation status. 

Future work will involve external annotators, practitioner-informed weighting, and evaluation of remediation decision quality and subsequent exploitation outcomes.

\section*{Data and Code Availability}

The code of the H-SCORE pipeline is available at \url{https://github.com/mellica97/hscore-v2}. The rubric with its worked examples and the expert reference set of 106 CVEs, including the second annotator's labels, will be published, and an interactive dashboard of the labels for all 942 CVEs, with the reason and cited source for every label, will be hosted publicly. During review, the reference set and the dashboard are provided as supplementary material.

The evidence snapshot contains copies of third-party web pages and cannot be redistributed, so the dashboard shows only the link and the short supporting passage for each rating. The snapshot is available from the authors on request. Because the pipeline records the hash of every prompt and evidence page, the inputs of any run can be verified against it. New runs may give slightly different outputs for both hosted and open-weight models, since we observed Qwen answer a repeated prompt differently, even at temperature 0.
\ifCLASSOPTIONcompsoc

\section*{Acknowledgment}
The authors acknowledge the use of generative AI tools for code development and language refinement and rephrasing of selected portions of the manuscript. All revisions were reviewed by the authors, who take full responsibility for the accuracy and integrity of the final manuscript.

\fi

\bibliographystyle{IEEEtran}
\bibliography{references}

\makeatletter
\def\@IEEEBIOphotodepth{1.0in}
\def\@IEEEBIOhangdepth{1.0in}
\makeatother

\vspace{-3.2em}

\begin{IEEEbiography}[{\includegraphics[
width=1in,height=1.20in,clip,keepaspectratio]
{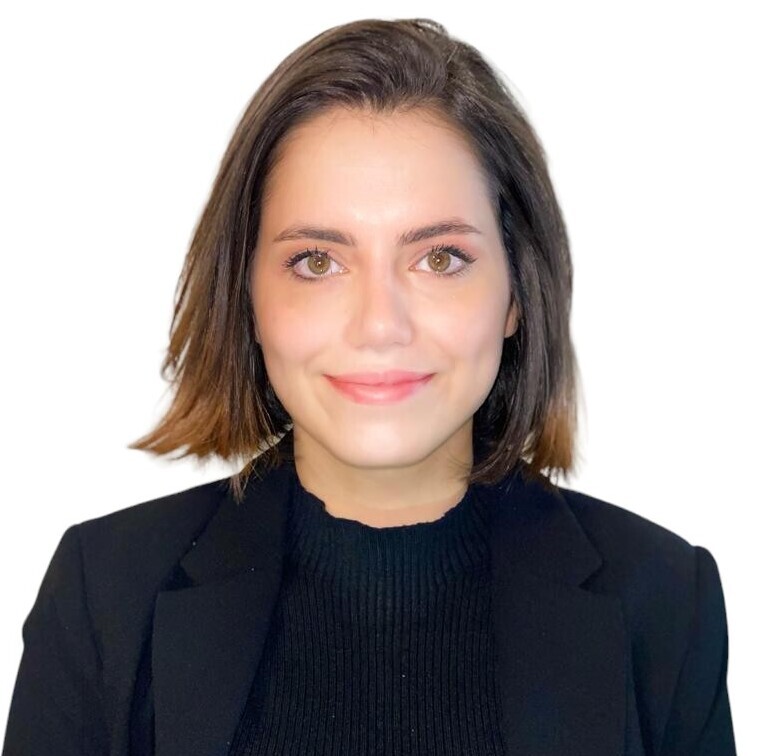}}]{Melika Akbarsharifi}
is a Ph.D. student in Electrical and Computer Engineering at the University of Arizona, Tucson, AZ, USA. Her research interests include LLM-based hardware and firmware security and vulnerability assessment.
\end{IEEEbiography}

\vspace{-3.2em}

\begin{IEEEbiography}[{\includegraphics[
width=1in,height=1.20in,clip,keepaspectratio]
{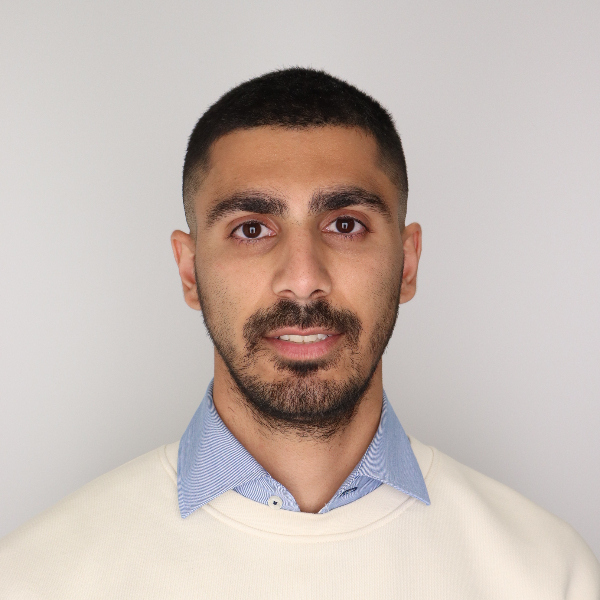}}]{Parsa Mirfasihi}
is a Ph.D. student in Electrical and Computer Engineering at the University of Arizona, Tucson, AZ, USA, and a Herbold Fellow. His research interests include hardware security and AI-assisted hardware design and verification.
\end{IEEEbiography}

\vspace{-3.2em}

\begin{IEEEbiography}[{\includegraphics[
width=1in,height=1.20in,clip,keepaspectratio]
{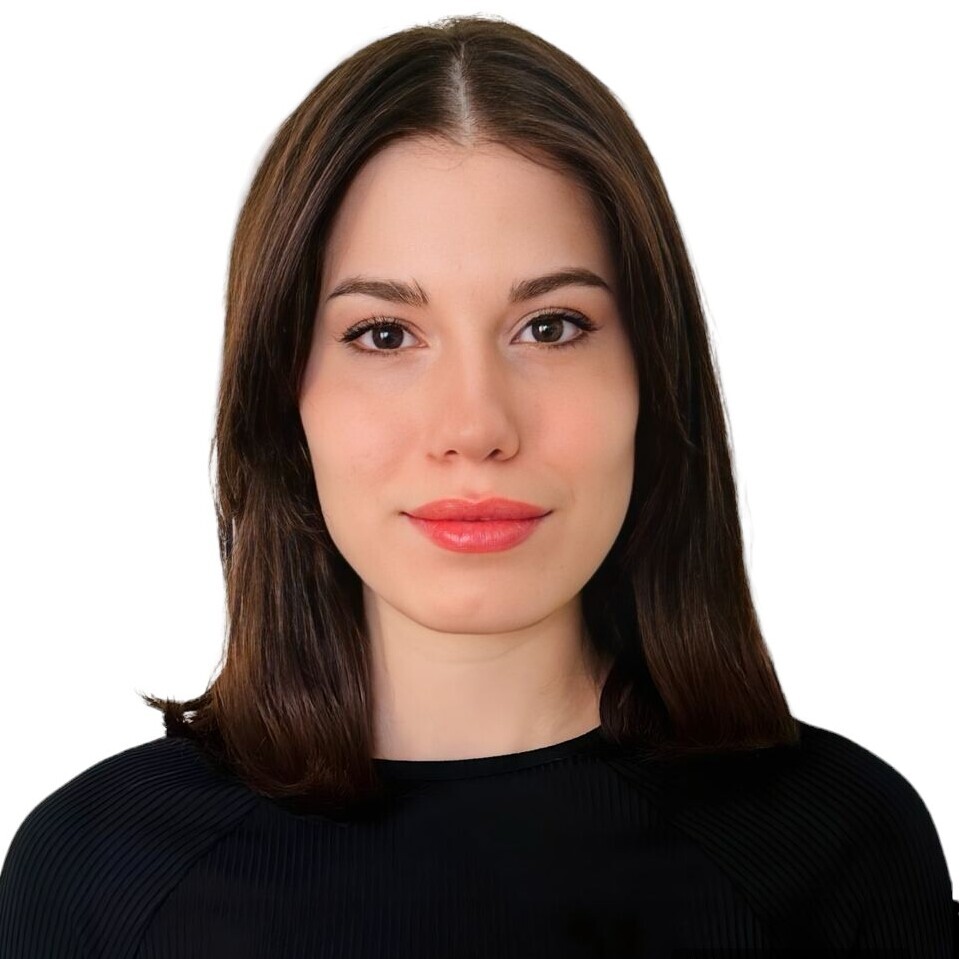}}]{Roxana Akbarsharifi}
is a Ph.D. student in Electrical and Computer Engineering at the University of Arizona, Tucson, AZ, USA. Her research interests include decision support systems and LLM-assisted vulnerability analysis.
\end{IEEEbiography}

\vspace{-3.2em}

\begin{IEEEbiography}[{\includegraphics[
width=1in,height=1.20in,clip,keepaspectratio]
{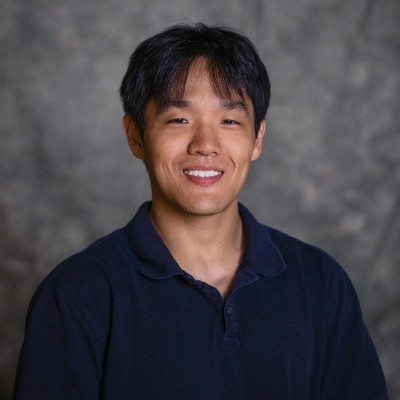}}]{Arthur Kim}
is a Ph.D. student in Electrical and Computer Engineering at the  University of Arizona, Tucson, AZ, USA. His research interests include machine learning for hardware design automation and security.
\end{IEEEbiography}

\vspace{-3.2em}

\begin{IEEEbiography}[{\includegraphics[
width=1in,height=1.20in,clip,keepaspectratio]
{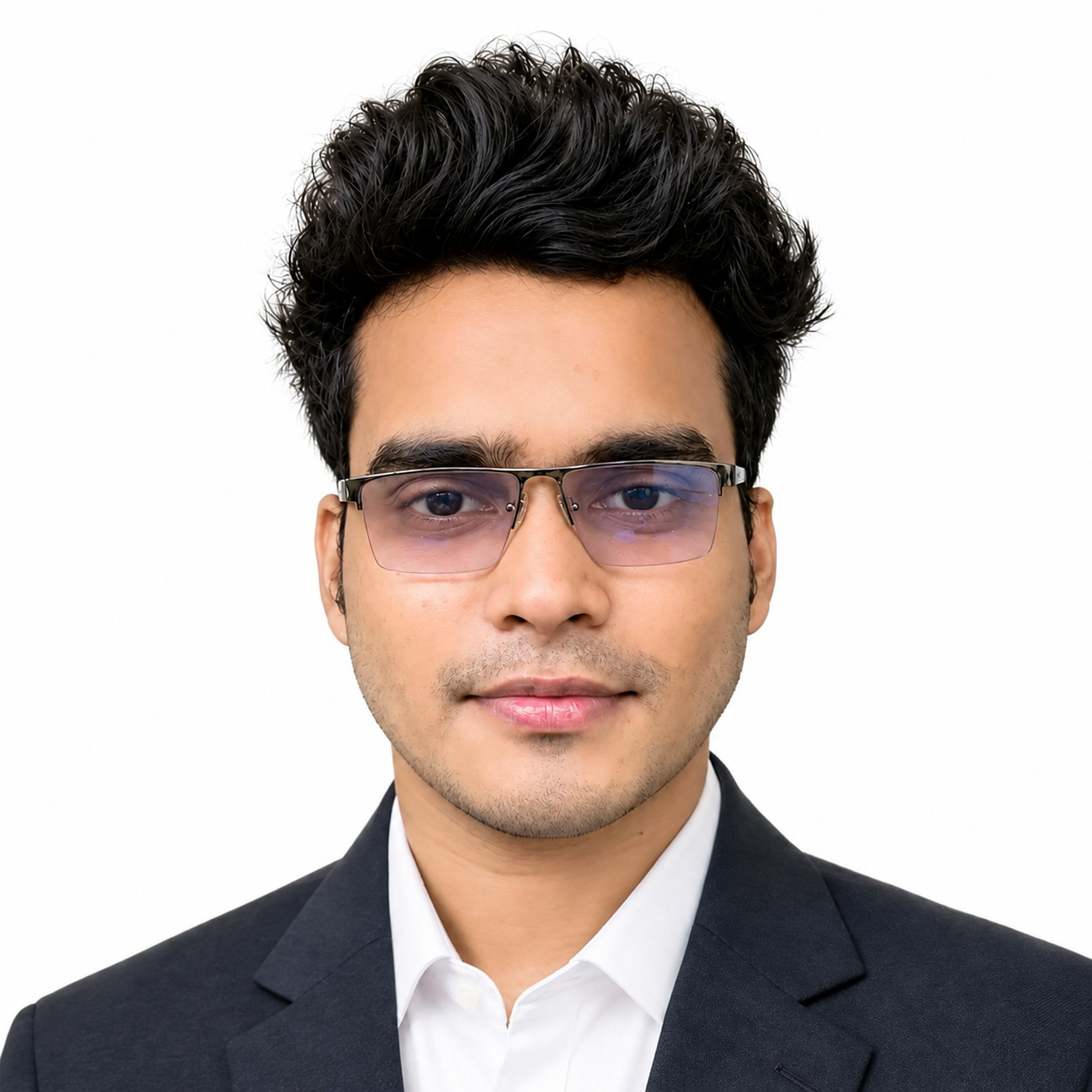}}]{Afjal H. Sarower} is pursuing a Ph.D. in Electrical and Computer Engineering at the University of Arizona, USA. His research interests include AI and hardware security, cyber-physical systems, cyber forensics, blockchain, cryptography, machine learning, and intrusion detection.
\end{IEEEbiography}

\vspace{-3.2em}

\begin{IEEEbiography}[{\includegraphics[
width=1in,height=1.20in,clip,keepaspectratio]
{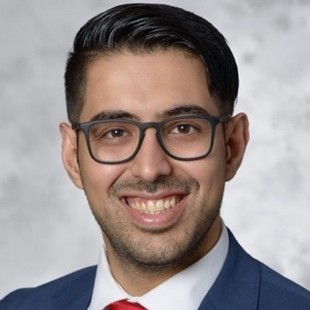}}]{Soheil Salehi}
is a Tenure-Track Assistant Professor in the School of Electrical, Computing, and Software Engineering at the University of Arizona, a Fellow of the Center for Semiconductor Manufacturing (CSM), and the Director of the Power-efficient, Resilient, Intelligent, and Secure Microsystems (PRISM) Lab. Before joining the University of Arizona in August 2022, he served as an NSF-Sponsored Computing Innovation Fellow (CIFellow) and Postdoctoral Research Fellow at the University of California, Davis. He received his Ph.D. and M.S. in Computer Engineering from the University of Central Florida. His research spans hardware security and secure AI hardware design, emerging architectures and resilient low-power VLSI, and generative AI for chip design and workforce development.
\end{IEEEbiography}

\vspace{-3.2em}

\begin{IEEEbiography}[{\includegraphics[
width=1in,height=1.20in,clip,keepaspectratio]
{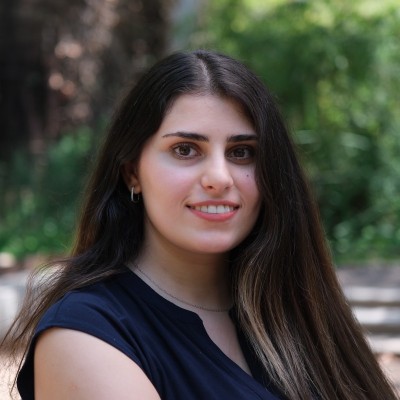}}]{Rozhin Yasaei}
is an Assistant Professor at the University of Arizona and Director of the MITHRA Lab. Her interdisciplinary appointments span the College of Information Science, School of Electrical, Computing, and Software Engineering, and the Department of Emergency Medicine. Her work advances artificial intelligence, machine learning, and cybersecurity for complex systems, with applications in cyber-physical systems, hardware security and design automation, and precision-health research. Yasaei’s leadership connects research, education, and workforce development. She is a Center for Semiconductor Manufacturing (CSM) Fellow, a Research Leadership Institute (RLI) Fellow, an AI Champion, an Associate Editor of the Journal of Hardware and Systems Security, a faculty advisor of the Women in CyberSecurity (WiCyS) chapter, and an organizing committee member of the AI Hardware Design League. 
\end{IEEEbiography}

\vfill

\end{document}